\documentclass[aps,prl,twocolumn,superscriptaddress,nofootinbib]{revtex4-2}
\usepackage{graphicx}
\usepackage{amsmath,amssymb}
\usepackage{bm}
\usepackage{xcolor}
\usepackage[version=4]{mhchem}
\usepackage{url}

\begin{document}

\title{Hidden Freedom in Machine-Learned Charges: Subsystem Chemical Potential Fixes Charge Transfer}

\author{Zhenzhu Li}
\email{zhenzhu.li@imperial.ac.uk}
\affiliation{Imperial Global Singapore, 1 CREATE Way
\#11-01, CREATE Tower,
Singapore, 138602}
\affiliation{Department of Materials, Imperial College London, London SW7 2AZ, UK}

\begin{abstract}
Machine-learning interatomic potentials now describe long-range electrostatics in two settings: charges fixed by the local chemical environment, and electrodes coupled to an electron reservoir.
Crystals built from metallic subsystems, such as the layers of the superconductors LaFeAsO and CaFeAsF, belong to neither: the subsystems exchange charge with each other at fixed total charge until their electronic chemical potentials align.
We show that energies and forces of neutral cells fix the capacitance between the subsystems but leave the charge transfer undetermined in both magnitude and direction, while including atomic partial charges as training targets repairs only the direction.
We find that the electronic chemical potential of each subsystem provides the essential supervision for this charge transfer. Our training scheme reproduces the charge transfer of density-functional theory to within 5\,\% and the chemical-potential difference to within 2\,\%, with unchanged accuracy in energies and forces.
Because the labels belong to single subsystems, they transfer to combinations never seen in training. From a pool of twelve labelled layers, a model trained on eight pairings predicts the direction of charge transfer in all thirteen unseen pairings with a sizeable driving force, and its magnitude within 10\,\% of density-functional theory in nine of them, whereas models trained on energies and forces alone fail. The cost of supervision therefore grows with the number of building blocks, not with the number of their combinations.
\end{abstract}

\maketitle

Long-range electrostatics has become a standard ingredient of machine-learning interatomic potentials (MLIPs)~\cite{rappe1991,ko2021,Cheng2025LES,Baldwin2026,macepolar2026,Grisafi2023metal,Falletta2025AllegroPol}.
Two situations are widely covered.
In the first, the charges are set by the local chemical environment and stay fixed when distant parts of the system move; latent charges learned from energies and forces (E/F) describe this regime~\cite{Cheng2025LES}.
In the second, an electrode exchanges electrons with a reservoir at constant potential, and the work function is learned from cells of varying electron number, as a label~\cite{bergmann2025,wang2025cpmlff} or as the derivative of a variational energy~\cite{song2026tccp,song2024jctc,shin2025qmml}.

\begin{figure*}[t]
\includegraphics[width=\textwidth]{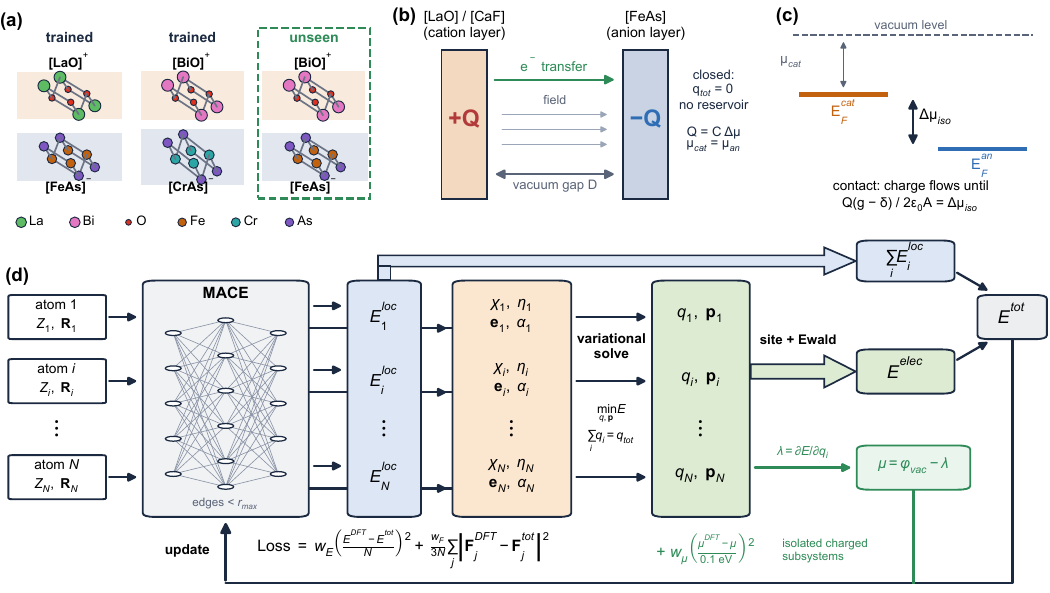}
\caption{(a) Modular layered crystals: a cation layer and an anion layer form one closed pair. 
(b) Closed two-conductor system: two layers exchange charge $Q$ across a gap at fixed total charge.
(c) Energy levels. Charge flows until the chemical potentials align, Eq.~(\ref{eq:identity}).
(d) Architecture and training of the $\mu$-MLIP [Eq.~(\ref{eq:model})]. The loss contains energies and forces of all training cells and the chemical-potential levels of the isolated charged subsystems (green).}
\label{fig:concept}
\end{figure*}

A third situation belongs to neither, and has been named as an open extension of the constant-potential case~\cite{song2026tccp}.
Two metallic subsystems that are not connected to an external reservoir exchange charge with each other at fixed total charge, until their electronic chemical potentials align [Fig.~\ref{fig:concept}(c)].
Examples are the charge-reservoir layers of iron-based superconductors and other modular layered crystals~\cite{kamihara2008,iyo2016,ogawa2025} [Fig.~\ref{fig:concept}(a)], misfit layer compounds~\cite{Zullo2023misfit}, graphene on metal contacts~\cite{giovannetti2008,khomyakov2009}, intercalated graphite~\cite{weller2005cac6} and metal--metal interfaces in catalysts~\cite{kitchin2004}.
We call such a system ``closed'' [Fig.~\ref{fig:concept}(b)]. Its thermodynamic variables are the internal charge transfer $Q$, and the conjugate driving force $\Delta\mu$, which is the difference between the electronic chemical potentials of the isolated subsystems.
For metallic layers of area $A$ across a gap $g$ the two are tied by a parameter-free capacitor identity, which the DFT data of all our systems obey,
\begin{equation}
Q=C\,\Delta\mu,\qquad C=\frac{2\varepsilon_0A}{g-\delta},
\label{eq:identity}
\end{equation}
with $\delta$ the charge-sheet offset and the factor 2 for the two gaps of the periodic cell.
$Q$ is the doping level of each subsystem. A model that predicts an incorrect $(Q,\Delta\mu)$ pair cannot be trusted outside the configurations it was trained on.

The cell of a closed system is neutral, and this hides a freedom in the learned charges.
E/F of neutral cells fix the capacitance $C$ but neither the sign nor the magnitude of $\Delta\mu$, and atomic partial charges, the usual charge target~\cite{ko2021,Shaidu2024}, repair only the sign.
The error is not confined to the charges: the energy of charge transfer is $-\tfrac12Q\Delta\mu$, so the interaction of the subsystems beyond the cutoff, and every force derived from it, is wrong by the product of both errors.
Here we show that the missing information is the electronic chemical potential of each subsystem and that a few charged calculations of the isolated subsystems supply it. A model supervised in this way, a $\mu$-supervised MLIP ($\mu$-MLIP), learns the correct charge transfer and transfers to combinations of subsystems it has never seen [Fig.~\ref{fig:concept}].

\textit{Model architecture.}
Each atom carries a Gaussian monopole $q_i$ and dipole $\bm p_i$ ($\sigma=1.5$~\AA). The energy is
\begin{multline}
E = E_\mathrm{loc}(\{\bm R\}) + \sum_i\Big[\chi_i q_i + \tfrac12\eta_i q_i^2 - \bm e_i\!\cdot\!\bm p_i + \frac{|\bm p_i|^2}{2\alpha_i}\Big] \\
+ E_\mathrm{Coul}[\{q,\bm p\}].
\label{eq:model}
\end{multline}
The electronegativity $\chi_i$, hardness $\eta_i>0$, local field $\bm e_i$, polarisability $\alpha_i>0$ and the charge-free energy $E_\mathrm{loc}$ are equivariant functions of the environment within $r_\mathrm{max}$, built on a MACE backbone~\cite{batatia2022mace}; $E_\mathrm{Coul}$ is the periodic Coulomb energy of the Gaussian multipoles.
The multipoles minimise $E$ at fixed total charge $q_\mathrm{tot}$.
The Lagrange multiplier of that constraint, $\lambda=\partial E/\partial q_i$, is common to all atoms; referred to the potential $\varphi_\mathrm{vac}$ of the multipoles in the vacuum, it gives the electronic chemical potential, $\mu=\varphi_\mathrm{vac}-\lambda$.
This is variational charge equilibration~\cite{rappe1991,song2026tccp,Shaidu2024} extended by dipoles. All models below share this architecture; they differ only in the supervised labels that enter the loss.

\begin{figure*}[t]
\centering
\includegraphics[width=0.82\textwidth]{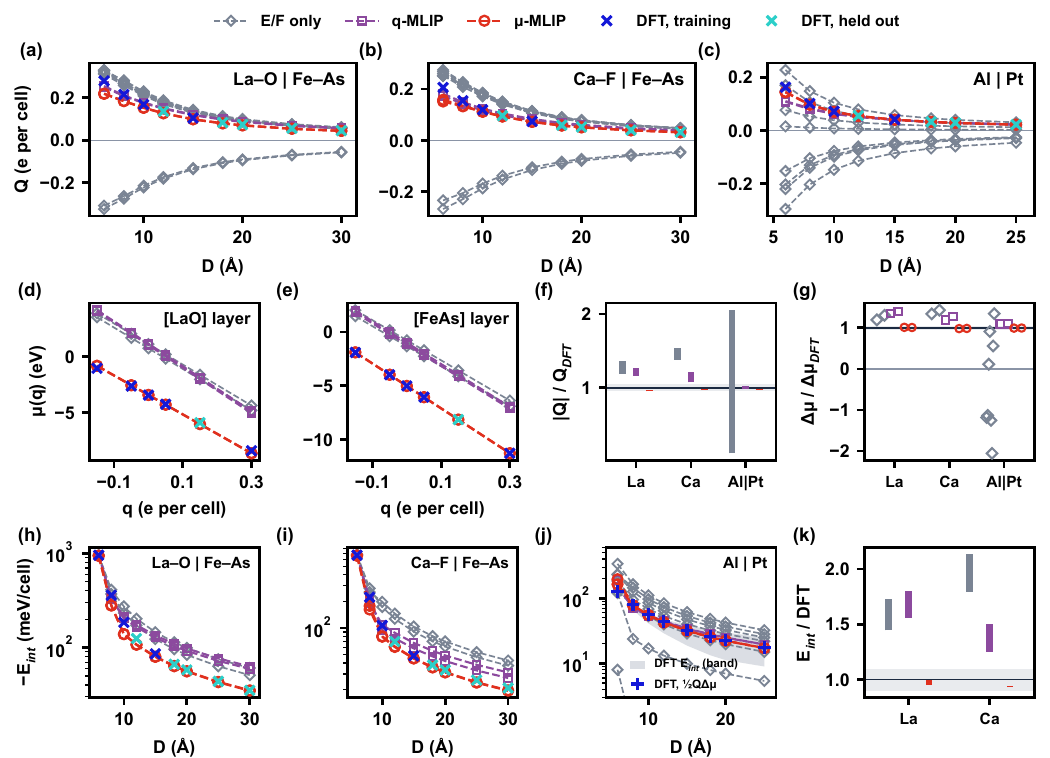}
\caption{Same architecture with three kinds of supervision ($r_\mathrm{max}=7.5$~\AA). 
(a--c) Transferred charge against the separation $D$. Energies and forces at $D=6$, 8, 10 and 15~\AA\ are trained on; $D=12$~\AA\ (validation) and $D\ge18$~\AA\ are held out. 
(d,e) Chemical-potential level $\mu(q)$ of the isolated [LaO] and [FeAs] layers of LaFeAsO. Five charge states are training labels of the $\mu$-MLIP; $q=+0.15\,e$ is held out.
(f) Prediction measured by $|Q|/Q_\mathrm{DFT}$ at $D\ge18$~\AA. Band: $\pm5\,\%$.
(g) Chemical-potential difference relative to DFT.
(h--j) Interaction energy of the stack relative to its isolated subsystems. 
(k) Interaction energy relative to DFT at $D\ge18$~\AA. Band: $\pm10\,\%$.}
\label{fig:three}
\end{figure*}

\textit{The hidden freedom.}
In density-functional theory the energy depends on the electron number $N$ and on the external potential $v$, $dE=\mu\,dN+\int\!\rho\,\delta v\,d\bm r$~\cite{parr1978,parrpearson1983,geerlings2003}.
Energies and forces of neutral cells sample the second term only, the response at fixed $N$.
The chemical potential $\mu_A=\partial E_A/\partial N_A$ of a subsystem and its hardness $\eta_A=\partial\mu_A/\partial N_A$ are derivatives along its own electron number, and in a closed pair they do not appear separately. Two conductors that have exchanged a charge $Q$ gain the energy
\begin{equation}
E_\mathrm{CT}=-Q\Delta\mu+\frac{Q^2}{2C}\;\xrightarrow{\;Q=C\Delta\mu\;}\;-\tfrac12C\,\Delta\mu^2 ,
\label{eq:cap}
\end{equation}
with $\Delta\mu=\mu_A-\mu_B$ and the hardnesses contained in $C$.
Table~\ref{tab:freedom} sorts what the data contain.
The magnitude of $\Delta\mu$ enters only through $E_\mathrm{CT}$, 5--14~meV/atom against fit errors of 1.5--2~meV/atom. The sign does not appear to second order in $Q$, and the common level $\tfrac12(\mu_A+\mu_B)$ does not appear at all: it is the multiplier of
the conserved total charge.

\begin{table}[t]
\caption{Supervision labels and what quantity requires for the charge transfer of a closed pair $A|B$. }
\label{tab:freedom}
\begin{ruledtabular}
\begin{tabular}{llll}
Quantity & Parity & In neutral E/F & Labels\\
\hline
Response $C$ & none & yes & E/F\\
Magnitude $|\Delta\mu|$ & none & only via $E_\mathrm{CT}$ & $\mu(q)$ \\
Sign of $\Delta\mu$ & $(\chi,\bm e)\to-(\chi,\bm e)$ & no, to $O(Q^2)$ & $\mu(q)$ \\
Level $\tfrac12(\mu_A+\mu_B)$ & $\chi_i\to\chi_i+\chi_0$ & no & $\mu(q)$ \\
\end{tabular}
\end{ruledtabular}
\end{table}

The model realises the last two rows exactly.
With the multipoles collected in $x=(q_i,\bm p_i)$, the charge-dependent part of Eq.~(\ref{eq:model}) is
\begin{equation}
E_\mathrm{ch}[x]=\tfrac12x^\mathsf{T}(H+J)x+b^\mathsf{T}x,\qquad c^\mathsf{T}x=q_\mathrm{tot},
\label{eq:quad}
\end{equation}
with $H=\mathrm{diag}(\eta_i,\alpha_i^{-1})$, $J$ the Coulomb kernel, $b=(\chi_i,-\bm e_i)$ the learned linear terms and $c$ the vector that sums the monopoles.
For $q_\mathrm{tot}=0$ two changes of the learned fields leave the energy and the forces of every configuration unchanged:
\begin{itemize}
\item \emph{Sign,} $(\chi,\bm e)\to-(\chi,\bm e)$: all multipoles are reversed, $(q,\bm p)\to-(q,\bm p)$, and with them $Q$ and $\Delta\mu$. This is the charge-equilibration form of the $q\to-q$ invariance of latent-charge models~\cite{Ibrahim2026exact}.
\item \emph{Uniform shift,} $\chi_i\to\chi_i+\chi_0$: no charge changes, while $\lambda\to\lambda+\chi_0$, so every chemical potential shifts by the same constant.
\end{itemize}
Negating the $\chi$ and $\bm e$ readout weights of a trained network reproduces its energies within $4\times10^{-13}$~eV and its forces within $3\times10^{-14}$~eV/\AA\ (Supplemental Material~\cite{SM}).
A charged cell breaks both symmetries, since $E(q_\mathrm{tot})-E(-q_\mathrm{tot})=2q_\mathrm{tot}\,\lambda(0)$. Training cells of an open electrode differ in electron number and therefore sample the $\mu\,dN$ term~\cite{song2026tccp}, whereas a closed system leaves the sign of the transferred charge undetermined.

\begin{figure*}[t]
\includegraphics[width=\textwidth]{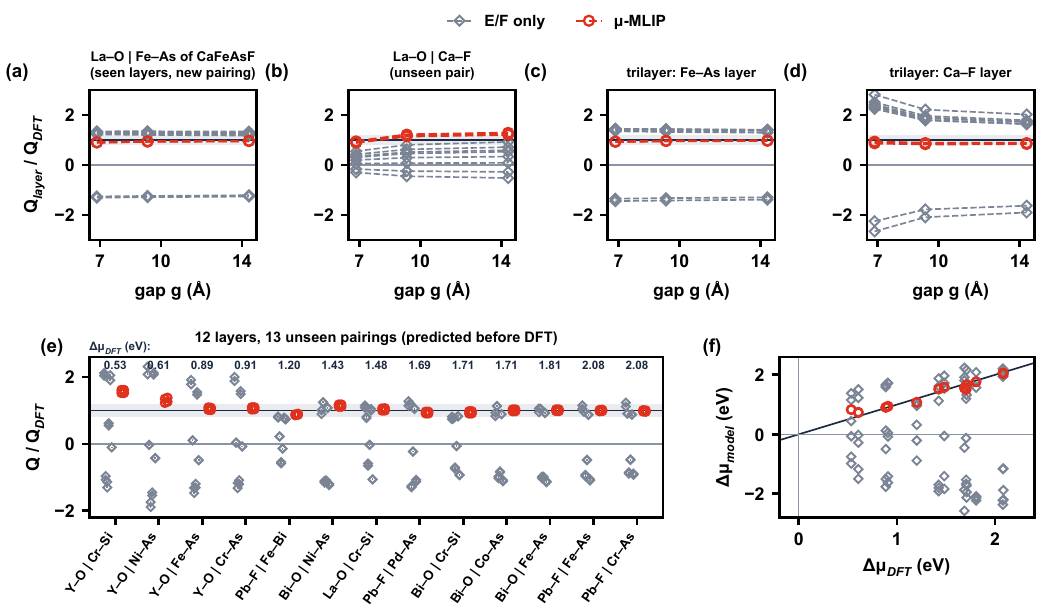}
\caption{Layer combinations absent from the training set, predicted without further training. Band: $\pm20\,\%$.
(a--d) Models trained on LaFeAsO and CaFeAsF: layer charge relative to DFT against the gap, for the $\mu$-MLIP (two seeds) and E/F-only models (eight initialisations). (a) [LaO] on the [FeAs] layer of CaFeAsF. (b) [LaO] on [CaF]. (c,d) [FeAs] and [CaF] layers of the stack [LaO]$|$[FeAs]$|$[CaF]. (e) Predicted transferred charge relative to DFT at $D=10$ and 15~\AA\ for the thirteen unseen pairings with $|\Delta\mu_\mathrm{DFT}|\ge0.5$~eV, ordered by $\Delta\mu_\mathrm{DFT}$ (top). (f) Predicted against DFT chemical-potential difference of the isolated layers for the same thirteen pairings. (e,f) Models trained on eight pairings of twelve layers (six E/F-only initialisations).}
\label{fig:unseen}
\end{figure*}

\textit{Systems and existing supervision.}
We use two closed systems (Supplemental Material).
The first is a pair of layers from a modular crystal: a cation layer, [LaO] or [CaF], and an [FeAs] layer, cut from LaFeAsO and CaFeAsF and separated by extending the cell by $D=6$--30~\AA, which widens each of the two interlayer gaps per cell by $D/2$; the cation layer donates electrons, with $\Delta\mu=1.589$ and 1.255~eV.
The second is the textbook capacitor, five-layer Al(111) and Pt(111) slabs with two equal vacuum gaps $D$, in which Al donates to Pt ($\Delta\mu=1.571$~eV).
The reference $Q$ is the induced density integrated between the gap midplanes, and the model charge is integrated in the same way, so no partitioning among atoms enters.

Figure~\ref{fig:three}(a--c) shows the freedom at work. Trained on E/F only, 5 of 15 independently initialised models transfer charge in the wrong direction, at unchanged E/F accuracy. The magnitude is open as well: in all eight pnictide models $|Q|$ is 19--54\,\% and $|\Delta\mu|$ 19--45\,\% too large, and for Al$|$Pt $Q$ lies anywhere between $-1.30$ and $+1.38$ times the DFT value. Each model keeps the ratio $Q/\Delta\mu$: it has learned the capacitor but not its state of charge.
Hirshfeld atomic charges~\cite{hirshfeld1977} as training targets ($q$-MLIP) fix the direction, but for the pnictides $Q$ remains 7--26\,\% and $\Delta\mu$ 19--40\,\% too large, and the chemical potentials of the charged layers are 3.2--5.2~eV off [Fig.~\ref{fig:three}(d--g)].
Charges of neutral cells carry no information on $\mu$, by the shift symmetry, and the partition is not the transferred charge: the Hirshfeld charge of the cation layers is 0.5--1.4 times the planar-integrated charge, since the charge transferred to a metal lies in front of its surface.
Both controls and a latent-charge model are detailed in the Supplemental Material.

\textit{$\mu$-MLIP.}
The data thus lack not the response $C$ but the reference: $\mu_A$ and $\mu_B$, two single-subsystem properties.
We therefore label each subsystem on its own [Fig.~\ref{fig:concept}(d)] with its electronic chemical potential, referenced to vacuum, at small net charge $q$ per cell,
\begin{equation}
\mu(q)=E_F(q)-V_\mathrm{vac}(q),
\label{eq:W}
\end{equation}
at $q=-0.15$, $-0.05$, 0, $+0.05$ and $+0.30\,e$. For a metallic subsystem this is the Fermi level relative to vacuum, since $E_F=\partial E/\partial N$~\cite{janak1978}; we call $\mu(q)$ its chemical-potential level.
$\mu(0)$ anchors the level of the subsystem and the slope its hardness, and a charged isolated subsystem breaks both symmetries.
Each subsystem is thus coarse-grained to two numbers, the counterparts of the electronegativity and chemical hardness of an atom~\cite{parr1978,parrpearson1983}; as between atoms, charge flows until the chemical potentials equalise~\cite{sanderson1951}, so a subsystem is labelled once and not once per combination.
Because $\chi_i$ and $\eta_i$ are local, what is learned on the isolated subsystem carries over to the combined system. No charge-related quantity of the combined system is labelled.

With these labels alone both errors disappear.
At the held-out separations [Fig.~\ref{fig:three}(f,g)], $Q/Q_\mathrm{DFT}$ is 0.95--0.97 for the [LaO] pair, 0.97--0.99 for the [CaF] pair and 0.984--0.987 for Al$|$Pt, and 
$\Delta\mu$ is 1.602--1.609, 1.231--1.237 and 1.560--1.564~eV, within 2\,\% of DFT.
Correct charges also give the right energy [Fig.~\ref{fig:three}(h--k)]. At $D=18$--30~\AA, entirely outside the cutoff, the E/F-only models overestimate the pnictide interaction energy by 45--113\,\% and the $q$-MLIP by 25--80\,\%, while errors of the $\mu$-MLIP are within 7\,\%. For Al$|$Pt the $\mu$-MLIP reproduces the capacitor term $-\tfrac12Q\Delta\mu$ of DFT within 3\,\%. A small energy or force test error therefore does not certify the long-range part of a potential.
The test errors, 1.54--1.79~meV/atom for the pnictides and 0.41--0.56 for Al$|$Pt, are no larger than those of the E/F-only models.
Figure~\ref{fig:three}(d,e) tests a charge state not used in training, $q=+0.15\,e$: it is reproduced within 11~meV for [FeAs] and [CaF] and with an error of 124--132~meV for [LaO], the largest misfit of the scheme (Supplemental Material).
Adding labels of the combined system, $Q(D)$ and $-\partial E/\partial Q$, changes $Q/Q_\mathrm{DFT}$ by at most 0.005 ($D\ge10$~\AA), so they are not needed.

At van der Waals contact ($D=2$--6~\AA) the $\mu$-MLIP gives only 0.55--0.79 of the charge integrated to the midplane, but the dipole of the induced charge between the layer planes, which sets their potential difference and needs no partition~\cite{yang2026smile}, stays within 22\,\% of DFT, against 1.32--2.02 times DFT for the $q$-MLIP (Supplemental Material, Sec.~S20). In the bonded crystal ($D=0$) the electron number of a layer is no longer a good variable.

\textit{Unseen combinations.}
Because the levels belong to single subsystems and share the vacuum reference, charge in a pair never combined in training should flow, without further training, until its two levels align.
Stacks were built from the rigid parent layers at a common in-plane cell, with gaps $g=6.8$, 9.3 and 14.3~\AA, and predictions were recorded before the DFT calculations (Supplemental Material).

For [LaO] on the [FeAs] layer of CaFeAsF, for [LaO] on [CaF], two donor layers that never meet in training and differ by only 0.26~eV, and for the three-layer stack [LaO]$|$[FeAs]$|$[CaF], the $\mu$-MLIP gives the direction and 0.83--1.29 of the DFT charges [Fig.~\ref{fig:unseen}(a--d)]. E/F-only models give $-0.5$ to $+0.9$ of the small [LaO]$|$[CaF] transfer and overestimate the stack charges up to 2.8-fold, two of the eight models with reversed signs.

Figure~\ref{fig:unseen}(e) tests transferability at scale. Five cation and seven anion layers can form 35 pairings. We train a model on eight pairings, in which each new layer occurs once (two seeds; test errors 1.0--2.6~meV/atom and 7--13~meV/\AA).
For all thirteen unseen pairings with $|\Delta\mu_\mathrm{DFT}|\ge0.5$~eV both seeds give the right direction, and $Q/Q_\mathrm{DFT}$ at $D=10$ and 15~\AA\ lies within 10\,\% of DFT for nine of them and within the pre-registered $\pm20\,\%$ window for eleven (Supplemental Material). Of the six E/F-only models, three transfer charge the wrong way in at least twelve pairings. Fig.~\ref{fig:unseen}(f) shows why: the model predicts $\Delta\mu$ of unseen pairs close to DFT and E/F-only models do not, so the accuracy of a transferred prediction can be estimated from single-subsystem calculations before any stack is computed.

\textit{Discussion.}
The result separates two tasks that are usually asked of one data set.
The response of the electrons, capacitance and polarisability, is contained in E/F of neutral cells, and a variational model learns it.
The reference, the chemical potential of each subsystem, is not, and a few charged single points supply it:
cut the system into its subsystems, compute each in vacuum at a few net charges, reference $E_F$ to the vacuum level, and add $\mu(q)$ to the loss. Atomic charges, charge partitions and labels of the combined system are not needed.

For open electrodes the same DFT quantity is already used, as a regression target~\cite{bergmann2025,wang2025cpmlff} or through E/F of charged cells~\cite{song2026tccp}, with the whole system as the charged object. The closed system, named there as an open extension~\cite{song2026tccp}, is that case at zero bias, with the parts as the charged objects.
Fragment-constrained equilibration~\cite{peeketi2026} fixes fragment charges from a partition and calibrates the fragment potentials externally; chemical-potential labels supply that reference directly.
Equilibration models also transfer charge between fragments that should keep an integer charge, which charge labels do not repair~\cite{vondrak2025}. The scheme therefore applies where the subsystems are metallic; gapped fragments, localised carriers and mixed valence need a response beyond quadratic hardness~\cite{verstraelen2013acks2}.

Large-scale simulations of modular crystals, contacts and interfaces need the internal doping to be right, which an E/F-trained potential does not guarantee even in sign.
Labels of each charged building block are reusable in every structure that contains it, so a library of labelled layers covers the combinatorial space of their stacks, in which new modular materials are searched for.

\textit{Acknowledgments}---We thank Dr.~Xia Liang and Dr.~Shuaishuai Yuan for helpful discussions and comments. The computational work for this article was performed on resources of the National Supercomputing Centre, Singapore (www.nscc.sg). This research is funded by the National Research Foundation, Prime Minister's Office, Singapore under its Campus for Research Excellence and Technological Enterprise (CREATE) programme.

\textit{Data availability}---The code for the model, its training and evaluation, the DFT labels, the checksummed predictions for the unseen pairings and the analysis scripts are available at \url{https://github.com/lizhenzhupearl/charge-aware-MLIP-constant-potential}.

\textit{Conflicts of interest}---The authors declare no competing interests.

\textit{AI use disclosure}---Claude (Anthropic; Claude Opus models, accessed through Claude Code, 2026) was used to write and debug code for model training, evaluation and data analysis, to generate the figures from the computed data, and to draft and revise parts of the text. The authors designed the study, fixed the physical criteria and pre-registered tests, and reviewed all code, numerical results, figures and text. The DFT reference calculations were run with standard codes and checked by the authors. The authors take full responsibility for the content.

\nocite{kresse1996,kresse1999,blochl1994,perdew1996}%
\bibliography{refs_v5}

\end{document}